\documentclass[lettersize,journal]{IEEEtran}

\usepackage{amsmath,amssymb,bm}
\usepackage{booktabs}
\usepackage{array}
\usepackage{tabularx}
\usepackage{multirow}
\usepackage{makecell}
\usepackage{enumitem}
\usepackage{graphicx}
\usepackage{cite}
\usepackage{url}
\graphicspath{{assets/figures/}}

\newcolumntype{Y}{>{\centering\arraybackslash}X}
\newcolumntype{L}{>{\raggedright\arraybackslash}X}

\newcommand{\ind}{\mathbb{I}}
\newcommand{\calA}{\mathcal{A}}

\newcommand{\calC}{\mathcal{C}}
\newcommand{\calD}{\mathcal{D}}
\newcommand{\calE}{\mathcal{E}}
\newcommand{\calG}{\mathcal{G}}
\newcommand{\calL}{\mathcal{L}}
\newcommand{\calM}{\mathcal{M}}
\newcommand{\calN}{\mathcal{N}}
\newcommand{\calR}{\mathcal{R}}
\newcommand{\calS}{\mathcal{S}}
\newcommand{\calT}{\mathcal{T}}

\title{SwiftDSR: Large Language Model Policy Learning for Efficient Distribution System Service Restoration}

\author{Chenghao~Yang,
Heqing~Huang,~\IEEEmembership{Member,~IEEE,}
Yuzhang~Lin,~\IEEEmembership{Senior Member,~IEEE,} and~Sai~Qian~Zhang,~\IEEEmembership{Member,~IEEE}%
}

\begin{document}
\markboth{}%
{Yang \MakeLowercase{\textit{et al.}}: SwiftDSR: Large Language Model Policy Learning for Efficient Distribution System Service Restoration}
\maketitle

\begin{abstract}
Post-disaster distribution system restoration (DSR) requires coordinated repair crew (RC) dispatch, mobile power source (MPS) deployment, and network switching. Multi-period mixed-integer linear programming (MILP) captures these coupled decisions, but its computational cost limits timely dispatch on larger feeders. To address this challenge, SwiftDSR, an optimization-guided large language model (LLM) policy for multi-resource restoration, is proposed in this paper. Dispatch actions are generated through a unified structured command language. The policy is initialized by supervised fine-tuning (SFT) on offline MILP demonstrations and refined through closed-loop reinforcement learning (RL) with physical simulation feedback. At deployment, commands can be generated and validated at each decision period without solving an online mathematical program. 
Test results on the IEEE 13-, 33-, and 123-node feeders show that the proposed SwiftDSR can generate dispatch decisions within seconds to minutes, much faster than an MILP which often cannot find an optimal solution within hours. In addition, it is also shown that the SwiftDSR finds more effective restoration strategies than time-limited MILP and existing multi-agent reinforcement learning (MARL) frameworks, while maintaining a low voltage violation rate.
\end{abstract}


\section*{Nomenclature}
\begingroup
\footnotesize
\setlength{\itemsep}{0pt}
\setlength{\parskip}{0pt}

\noindent\textit{Abbreviations}
\begin{IEEEdescription}[\IEEEsetlabelwidth{SwiftDSR\enspace}\IEEEusemathlabelsep]
\setlength{\itemsep}{0pt}\setlength{\parsep}{0pt}
\item[MARL] Multi-agent reinforcement learning.
\item[GPU] Graphics processing unit.
\item[DP, DSR] Damage point and distribution system restoration.
\item[DRL, LLM] Deep reinforcement learning and large language model.
\item[GAGPO] Generalized advantage grouped policy optimization.
\item[KL, LoRA] Kullback--Leibler divergence and low-rank adaptation.
\item[MILP] Mixed-integer linear program.
\item[MPS, RC] Mobile power source and repair crew.
\item[SFT, RL] Supervised fine-tuning and reinforcement learning.
\item[VVR] Voltage violation rate.
\end{IEEEdescription}

\noindent\textit{Sets, Graphs, and Indices}
\begin{IEEEdescription}[\IEEEsetlabelwidth{$\calL,\calD,\calR,\calM,\calS$}\IEEEusemathlabelsep]
\setlength{\itemsep}{0pt}\setlength{\parsep}{0pt}
\item[$\calG^{\rm e},\calG^{\rm tr}$] Electrical network $(\calN,\calE)$ and transportation graph $(\calN^{\rm tr},\calE^{\rm tr})$.
\item[$\calL,\calD,\calR,\calM,\calS$] Sets of loads, damage points, RCs, MPSs, and switches.
\item[$\calC,\calC_{\rm train}$] Scenario set and training subset.
\item[$\calT$] Set of decision periods $\{0,\ldots,T-1\}$ of duration $\Delta t$.
\item[$\calL_n,\calN_m$] Loads at bus $n$ and compatible connection buses for MPS $m$.
\item[$\Phi_n,\Phi_{ij}$] Active phase sets at bus $n$ and branch $(i,j)$.
\item[$\calL^{\rm hi}$] High-priority customer load subset ($\calL^{\rm hi}=\{\ell\in\calL\mid w_\ell\ge5.0\}$).
\item[$\ell,d,r,m,s$] Indices for loads, damaged components, RCs, MPSs, and switches.
\item[$i,j,n$] Bus indices and branch-end indices.
\item[$\phi,\psi$] Phase indices ($\phi,\psi \in \{\mathrm A,\mathrm B,\mathrm C\}$).
\item[$\varpi,p,\iota$] SFT sample index, response token index, and rollout trajectory index.
\end{IEEEdescription}

\noindent\textit{Physical, Action, and Resource Quantities}
\begin{IEEEdescription}[\IEEEsetlabelwidth{$\nu_r,\bar\nu_{r,d,t},b_{r,t}$\enspace}\IEEEusemathlabelsep]
\setlength{\itemsep}{0pt}\setlength{\parsep}{0pt}
\item[$P_\ell,Q_\ell,w_\ell$] Active demand, reactive demand, and priority weight of load $\ell$.
\item[$q_d,z_{d,t},\chi_{d,t}$] Required workload, cumulative repair, and binary completion indicator.
\item[$\nu_r,\bar\nu_{r,d,t},b_{r,t}$] Repair rate, dispatch rate cap, and remaining repair-work budget of RC $r$.
\item[$v_r,v_m$] Road speeds of RC $r$ and MPS $m$.
\item[$\tau^{\rm tr},\tau^{\rm act}$] Road travel time and active duration of arrival period.
\item[$\kappa_d$] Concurrent-crew cap at damage point $d$.
\item[$p^{\rm MPS}_{m,t},q^{\rm MPS}_{m,t}$] Active and reactive output of MPS $m$.
\item[$\overline P_m,\overline S_m,e_{m,t}$] Active-power limit, apparent capacity, and stored energy of MPS $m$.
\item[$u^{\rm MPS}_{m,t},\tau^{\rm svc}_{m,t}$] Connection status and service duration of MPS $m$.
\item[$\sigma_{s,t},\bm\sigma_t$] Individual switch status and complete network switch configuration.
\item[$s_t,h_t,g(\cdot)$] Physical environment state, observation prompt, and observation mapping.
\item[$\mathbf y_t,\mathcal P,\mathcal V$] Policy text response, canonical command parser, and group-level validator.
\item[$a_t,F_c$] Composite control action and one-step state transition.
\end{IEEEdescription}

\noindent\textit{Electrical and Topology Quantities}
\begin{IEEEdescription}[\IEEEsetlabelwidth{$V_{n,\phi,t},I_{ij,\phi,t}$\enspace}\IEEEusemathlabelsep]
\setlength{\itemsep}{0pt}\setlength{\parsep}{0pt}
\item[$I_{\ell,\phi}$] Phase current drawn by load $\ell$.
\item[$V_{n,\phi,t},I_{ij,\phi,t}$] Complex phase voltage phasor at bus $n$ and branch current on $(i,j)$.
\item[$I^{\rm src}_{n,\phi,t}$] Source current injected at bus $n$ by the substation and connected MPSs.
\item[$Z_{ij}^{\phi\psi}$] Three-phase branch impedance matrix entry.
\item[$V_\phi^{\rm nom}$] Feeder nominal phase-to-neutral bus-voltage reference phasor on phase $\phi$.
\end{IEEEdescription}

\noindent\textit{Objectives, Supervision, and RL Quantities}
\begin{IEEEdescription}[\IEEEsetlabelwidth{$\tau_c^{\rm ref},\mathcal K(\cdot),\mathcal D_{\rm SFT}$\enspace}\IEEEusemathlabelsep]
\setlength{\itemsep}{0pt}\setlength{\parsep}{0pt}
\item[$u_{\ell,t},\bar u_{\ell,t},\eta_t$] Continuous within-period service, end-of-period service ratio, and weighted service ratio.
\item[$D_w,\omega_t$] Total priority-weighted active demand and temporal service weight.
\item[$J_{\rm svc},J_{\rm ep}$] Cumulative/endpoint weighted service score.
\item[$T_{\rm rep},J_{\rm hi},r_t^{\rm train}$] All-repair time, high-priority score, and shaped RL training reward.
\item[$\tau_c^{\rm ref},\mathcal K(\cdot),\mathcal D_{\rm SFT}$] MILP reference schedule, trajectory compiler, and multi-feeder SFT dataset.
\item[$\pi_\theta,\mathcal L_{\rm SFT},\mathcal L_{\rm RL}$] SwiftDSR policy, supervised loss, and GAGPO policy gradient loss.
\item[$R,\bar V_c,\widetilde A,A$] Discounted return, grouped value proxy, raw GAE, and normalized advantage.
\item[$\varrho,S^{\rm dual},\widehat K$] Token probability ratio, dual-clipped surrogate, and sample KL divergence.
\item[$\mathcal B,\langle\cdot\rangle_\xi$] Optimization minibatch and masked loss reduction.
\item[$L_{\rm swift},L_{\rm gen}$] Total decision loop latency per step and model generation latency.
\end{IEEEdescription}
\endgroup

\section{Introduction}
\label{sec:intro}

\IEEEPARstart{P}{ost-disaster} DSR can be characterized as a sequential decision process in which logistical field operations and electrical network dynamics evolve concurrently~\cite{panteli2015grid,wang2016review}. Coordinated management across RCs, MPSs, and network switching operations is required for effective restoration~\cite{lei2018mobile,kim2019mobile}. RCs must be routed through road networks to repair faults, while temporary local generation is supplied by MPSs under power and energy capacity limits. Concurrently, sectionalizing and tie switches are reconfigured to isolate faults, form viable microgrids, or re-energize priority loads. When these actions are decoupled or scheduled myopically, the overall efficiency of restoration can be substantially degraded: feeder energization may be delayed when RCs are dispatched without regard to topological criticality, MPS energy may be prematurely depleted if units are connected before main delivery corridors are restored, and switching actions may become redundant if performed before branch recovery.

MILP has been widely adopted for sequential service restoration in unbalanced distribution systems~\cite{chen2018sequential,arif2022switching}. Equipment repairs, network reconfiguration, and distributed generation dispatch have been jointly optimized~\cite{arif2018outage}, while RC and MPS dispatch have been coordinated with service restoration~\cite{lei2019resilient}. Additional work has incorporated microgrid formation~\cite{chen2016microgrids} and soft open points for multi-period coordination~\cite{ding2020multiperiod}. When complete horizon information is available and the MILP is solved to optimality, globally optimal restoration trajectories can be obtained. In practical online emergency response, however, MILP execution is hindered by the combinatorial growth of binary and integer decision variables with feeder size, damage points, resource fleets, and time horizons. Under tight disaster response time limits, feasible integer solutions may not be found, and large optimality gaps may remain at termination. Furthermore, the long computation times cause decision latencies. The continuously evolving field conditions may render the strategy outdated when obtained.

To overcome the computational limitations of optimization-based methods such as MILP, DRL, with offline training and fast online inference, has been studied for DSR. Simulation-based online dynamic programming has been used to dispatch RCs and MPSs~\cite{li2025odp}. MARL has been applied to mobile energy storage routing~\cite{wang2022maddqn}, joint MPS and RC dispatch~\cite{wang2024microgrid}, and hierarchical crew dispatch in multi-energy microgrids~\cite{qiu2023hierarchical}, while network reconfiguration and emergency load shedding have been addressed by DRL over graph representations~\cite{jacob2024graph}. Crew dispatch has also been learned with distributionally robust DRL~\cite{fazlhashemi2026drrl} and Transformer-based DRL~\cite{amani2026crew}. However, these policies typically rely on fixed-dimensional action spaces or address individual subproblems, such as crew routing or switching, which limits their application to the coordinated dispatch of heterogeneous resources or the transfer of learned policies across different scenarios or systems. Finally, it is challenging to stabilize the training of DRL from a randomized initialization. 

LLMs provide an expressive alternative for policy representation~\cite{majumder2024llm}. When heterogeneous system states are serialized into structured text tokens and discrete restoration primitives are emitted autoregressively, actions on feeders with different topologies and resource configurations can be represented by the same command grammar. The pretraining of LLMs also gives them the reasoning capability leading to more stable fine-tuning processes than cold-start training of standard DRL. There have been recent attempts to  apply LLMs to grid restoration tasks. Sequential restoration has been addressed with a physics-informed decision transformer~\cite{zhao2024pidt} and an LLM fine-tuned for chain-of-thought reasoning~\cite{liu2026cot}, but decisions in both studies are limited to network switching. RCs and MPSs are incorporated in LARA~\cite{warrier2026lara}, but it is limited to leveraging the zero-shot capability in selecting strategies from a limited number of prevalidated action candidates; furthermore, power-flow and voltage constraints are not considered. Therefore, the capability of LLMs has not been fully explored for learning a joint RC, MPS, and switching policy under coupled electrical and logistical constraints.

To address these gaps, we propose SwiftDSR, a comprehensively LLM fine-tuning framework to learn restoration policies across heterogenous resources under physical constraints. Joint RC, MPS, and switching decisions are represented through a structured command grammar. Offline MILP solutions are used as demonstrations for SFT, followed by closed-loop RL with physical simulation feedback. At deployment, commands are generated, parsed, and validated before execution without an online optimization solver, rendering fast and high-quality decision support. 
The main contributions are as follows:
\begin{enumerate}[label=\arabic*), leftmargin=*, itemsep=0.5pt, topsep=1pt, parsep=0pt]
\item \textbf{Unified Multi-Resource Dispatch Architecture:} Joint dispatch of RCs, MPSs, network switches, and wait actions is formulated as autoregressive sequence generation over a topology-agnostic command grammar, which is shared by feeders of different sizes.
\item \textbf{Optimization-Guided Policy Learning:} A two-stage learning scheme is developed, in which the policy is initialized by SFT on offline MILP demonstrations and refined by closed-loop policy-gradient RL on simulated restoration trajectories.
\item \textbf{Online Dispatch without Mathematical Programming:} Dispatch commands are generated within seconds per period, parsed and validated, and executed in a closed loop with power-flow feedback.
\item \textbf{Evaluation across Three Feeders:} A single LLM model with knowledge transferability is trained and tested on the multiple test systems, demonstrating the superior performance over state-of-the art MILP and MARL methods. 
\end{enumerate}

\section{Preliminaries and Problem Formulation}
\label{sec:problem}

The DSR problem is formulated over two coupled networks with distinct topologies: the electrical distribution network $\calG^{\rm e}=(\calN,\calE)$ and the transportation road network $\calG^{\rm tr}=(\calN^{\rm tr},\calE^{\rm tr})$. 
The restoration horizon is discretized into decision periods $\calT=\{0,\ldots,T-1\}$ of equal duration $\Delta t$. A restoration scenario $c\in\calC$ is defined by initial damage locations, load demands, and priorities ($P_\ell, Q_\ell, w_\ell$), initial mobile resource positions and capacities, road-network topology, initial switch configurations, and horizon length $T$. 
The sets $\calL$, $\calD$, $\calR$, $\calM$, and $\calS$ denote customer loads, DPs, RCs, MPSs, and remotely controllable switches, respectively. Active phase sets for bus $n$ and branch $(i,j)$ are denoted by $\Phi_n$ and $\Phi_{ij}$. All formulations are developed for three-phase unbalanced systems (phases A, B, and C), with single-phase and two-phase laterals represented by active phase masks. State, action, and objective definitions are applied consistently across all test feeders evaluated in Section~\ref{sec:studies}.

The feeder-level nominal phase-to-neutral bus-voltage reference phasor on phase $\phi$ is denoted by $V_\phi^{\rm nom}$
. It serves as the reference phasor for load currents $I_{\ell,\phi}$ and voltage-limit checks, in contrast to the time-varying, location-dependent bus voltage phasors $V_{n,\phi,t}$ determined by network power flows.

At decision period $t$, the physical environment state is defined as the tuple $s_t = \left(\bm\sigma_t,\, \mathbf z_t,\, \mathbf x^{\rm RC}_t,\, \mathbf x^{\rm MPS}_t,\, \mathbf u_{t-1},\, t,\, c\right)$,
which comprises switch configuration $\bm\sigma_t=(\sigma_{s,t})_{s\in\calS}$, cumulative repair progress $\mathbf z_t=(z_{d,t})_{d\in\calD}$, RC states $\mathbf x^{\rm RC}_t$ (locations, transit distances, remaining non-replenishable repair-work budgets $(b_{r,t})_{r\in\calR}$), MPS states $\mathbf x^{\rm MPS}_t$ (locations, transit distances, connection statuses, setpoints, stored energy), previous-period load service $\mathbf u_{t-1}=(u_{\ell,t-1})_{\ell\in\calL}$, period index $t$, and scenario configuration $c$.

In the formulation, a composite control action $a_t=(a^{\rm switch}_t,\mathbf a^{\rm RC}_t,\mathbf a^{\rm MPS}_t)\in\calA(s_t)$ is selected at each state $s_t$, where $\calA(s_t)=\calA^{\rm switch}(s_t)\times\calA^{\rm RC}(s_t)\times\calA^{\rm MPS}(s_t)$ is the admissible action set defined by the physical and operational constraints of the respective components described below. A global wait command, under which all resources are held in place, is always included in the action set. Given an admissible action $a_t$, the successor state $s_{t+1}=F_c(s_t,a_t)$ is deterministically computed by the environment (power grid and transportation network) simulator. 

The four core components will be detailed in this section: the distribution network (Section~\ref{ssec:network}), repair crew dispatch (Section~\ref{ssec:rc}), mobile power source dispatch (Section~\ref{ssec:mps}), and restoration objectives and evaluation criteria (Section~\ref{ssec:objective}). The observation prompt and command interface used by the policy will be presented in Section~\ref{sec:swiftdsr}.

\subsection{Distribution Network}
\label{ssec:network}

The electrical network conditions, including line routes, load connections, and switch locations, are established by the scenario and are modified by the restoration schedule solely through switch positions and mobile resources (Table~\ref{tab:net}).

\subsubsection{Lines}
\textbf{Parameters.} For branch $(i,j)\in\calE$, the parameters are three-phase impedance matrix $Z_{ij}^{\phi\psi}$ and phase set $\Phi_{ij}$; conductor type and line length are incorporated into $Z_{ij}^{\phi\psi}$.

\textbf{States.} No independent control state is assigned to a branch; its conducting status at period $t$ is derived from the switch statuses and repair completion indicators $\chi_{d,t}$ from Section~\ref{ssec:rc}. The electrical states (bus voltages $V_{n,\phi,t}$ and branch currents $I_{ij,\phi,t}$) are determined by the power-flow model below.

\textbf{Model.} Let $I^{\rm src}_{n,\phi,t}$ denote current injected at bus $n$ by the connected substation/MPS, and let $\calL_n$ be the set of connected loads. Kirchhoff's current law (KCL) at bus $n$, phase $\phi$ is given by
\begin{equation}
\sum_{j:(n,j)\in\calE}I_{nj,\phi,t}
-\sum_{i:(i,n)\in\calE}I_{in,\phi,t}
=I^{\rm src}_{n,\phi,t}
-\sum_{\ell\in\calL_n}u_{\ell,t}I_{\ell,\phi},
\label{eq:kcli}
\end{equation}
where $u_{\ell,t}$ is the service fraction defined below. For a constant-power load with per-phase demand $P_{\ell,\phi}+\mathrm{j}Q_{\ell,\phi}$, the current drawn by load $\ell$, $I_{\ell,\phi,t}=((P_{\ell,\phi}+\mathrm{j}Q_{\ell,\phi})/V_{n,\phi,t})^*$, depends nonlinearly on the actual bus voltage $V_{n,\phi,t}$. To obtain a linear power-flow model for the offline MILP, $V_{n,\phi,t}$ in this expression is approximated by the nominal reference phasor $V_\phi^{\rm nom}$, which yields the constant load current $I_{\ell,\phi}\approx (P_{\ell,\phi}-\mathrm{j}Q_{\ell,\phi})/(V_\phi^{\rm nom})^*$ used in \eqref{eq:kcli}.
Across a conducting branch $(i,j)$, the coupled three-phase voltage drop is given by
\begin{equation}
V_{j,\phi,t}-V_{i,\phi,t}
+\sum_{\psi\in\Phi_{ij}}Z_{ij}^{\phi\psi}I_{ij,\psi,t}=0,
\qquad \phi\in\Phi_{ij}. \label{eq:vdropabc}
\end{equation}
The circuit representation \eqref{eq:kcli}--\eqref{eq:vdropabc} thus forms the linear power-flow model used in the offline MILP. In contrast, in the environment simulator used for RL training and evaluation, the nonlinear three-phase power flow with constant-power loads is solved by forward/backward sweeps.

\subsubsection{Loads}
\textbf{Parameters.} Load $\ell\in\calL$ is characterized by active power $P_\ell$, reactive power $Q_\ell$, priority weight $w_\ell$, phase set $\Phi_n$ at host bus $n$, and a constant-power characteristic.

\textbf{States.} The within-period service fraction $u_{\ell,t}\in[0,1]$ is the effective fraction of period $t$ during which load $\ell$ is energized, with the end-of-period value denoted by $\bar u_{\ell,t}\in[0,1]$.

\subsubsection{Switches}
\textbf{Parameters.} Each switch $s\in\calS$ is located on an assigned segment of $\calG^{\rm e}$ and is remotely controllable. Sectionalizing and tie switches are initially configured as normally closed and normally open, respectively.

\textbf{States.} The binary switch status $\sigma_{s,t}\in\{\text{open},\text{closed}\}$ is collected in vector $\bm\sigma_t$.

\textbf{Actions.} A switching command is issued as an atomic batch action $a^{\rm switch}_t=(\Delta\sigma_{s,t})_{s\in\calS}\in\calA^{\rm switch}(s_t)$ per decision period: any number of open and close operations may be submitted together as a single batch action. A switching action batch is admissible if and only if the resulting conducting network forms a forest (circuit rank zero), with no closed loops in any energized island. An empty switching batch (preserving all current switch statuses) is always admissible.

\begin{table}[!t]
\caption{Operational and Topological Constraints of the Distribution Network}
\label{tab:net}
\centering
\footnotesize
\setlength{\tabcolsep}{3.5pt}
\renewcommand{\arraystretch}{1.15}
\begin{tabularx}{\columnwidth}{@{}l>{\raggedright\arraybackslash}X@{}}
\toprule
\textbf{Aspect} & \textbf{Operational Formulation and Rules} \\
\midrule
Line Energization & Branch $(i,j)$ conducts only when every switch on it is closed and all line damage points are fully repaired ($\chi_{d,t}=1$). \\
Power Flow & Bus currents satisfy KCL \eqref{eq:kcli}; conducting branches obey the coupled three-phase voltage drop equation \eqref{eq:vdropabc}. \\
Voltage Limits & Per-phase voltage magnitudes at served load buses satisfy ANSI C84.1 Range~A limits: $0.95\le|V_{n,\phi,t}|/|V^{\rm nom}_\phi|\le1.05$. \\
Reference Source & Each energized island contains exactly one reference source (substation or reference MPS); secondary MPSs inject at fixed power. \\
Load Service & Service fraction $u_{\ell,t}\in[0,1]$ accounts for partial-period and partial-power service; end-of-period ratio $\bar u_{\ell,t}\in[0,1]$ is continuous. \\
No Load Shedding & Restored grid supply is maintained; temporary MPS supply may cease upon relocation. \\
Radiality & The conducting edge set forms a forest, admitting no closed loops in any energized island. \\
\bottomrule
\end{tabularx}
\end{table}

\subsection{Repair Crew Dispatch}
\label{ssec:rc}

\textbf{Parameters.} RC $r\in\calR$ is characterized by maximum repair rate $\nu_r$ (per interval $\Delta t = 1$~h), non-replenishable repair-work budget $b_{r,0}$ depleted in proportion to executed repairs, and transit speed $v_r$. The budget is measured in the same repair-work units as $q_d$. Damage point $d\in\calD$ is located at a fixed network coordinate, is assigned a total repair workload $q_d$, and can accommodate at most $\kappa_d$ concurrent crews ($z_{d,0}=0$). 

\textbf{States.} The state of crew $r$ is characterized by mode (idle, moving, repairing, or retired), current location on $\calG^{\rm tr}$, remaining transit distance, assigned repair target with requested rate cap, and remaining repair-work budget $b_{r,t}$. Cumulative repair progress $z_{d,t}$ and binary completion indicator $\chi_{d,t}=\mathbb I(z_{d,t}\ge q_d)$ are tracked for each damage point $d$.

\textbf{Actions.} RC dispatch is specified by a damage-point destination. Since the locations of all DPs are known after damage assessment, crews are dispatched directly to DPs rather than to intermediate nodes. Crew $r$ is dispatched through action $a^{\rm RC}_{r,t}\in\calA^{\rm RC}_r(s_t)$, under which the crew is routed to DP $d\in\calD$ and repair is requested with an explicit per-period rate cap $\bar\nu_{r,d,t}\le\nu_r$, or an idle/stop command (Table~\ref{tab:rc}) is issued. An action is admissible if the target $d$ is an active DP, the number of concurrent crews at $d$ does not exceed $\kappa_d$, and the remaining repair-work budget satisfies $b_{r,t}>0$. 

\vspace{-2pt}

\begin{table}[!t]
\caption{Operational Constraints of Repair Crew Dispatch}
\label{tab:rc}
\centering
\footnotesize
\setlength{\tabcolsep}{3.5pt}
\renewcommand{\arraystretch}{1.15}
\begin{tabularx}{\columnwidth}{@{}l>{\raggedright\arraybackslash}X@{}}
\toprule
\textbf{Aspect} & \textbf{Operational Formulation and Rules} \\
\midrule
Transit Dynamics & Travel across a road distance $\rho^{\rm tr}$ at speed $v_r$ takes $\tau^{\rm tr}=\rho^{\rm tr}/v_r$, leaving active working time $\tau^{\rm act}=\max\{0,\Delta t-\tau^{\rm tr}\}$. \\
Work Rate & Per-period repair work $\Delta z_{r,d,t}=\min\{\nu_r,\bar\nu_{r,d,t}\}\tau^{\rm act}_{r,t}$ is bounded by remaining workload $q_d-z_{d,t}$ and remaining repair-work budget $b_{r,t}$. \\
Concurrency Limit & At most $\kappa_d$ crews work simultaneously at damage point $d$; contributions of co-located crews add linearly. \\
Budget Depletion & The initial repair-work budget $b_{r,0}$ is non-replenishable. When $b_{r,t}=0$, crew $r$ cannot perform further repairs but remains mobile. \\
Location Coupling & Repair work is performed only at the exact damage location by a crew that has arrived and holds the task assignment. \\
\bottomrule
\end{tabularx}
\vspace{-10pt}
\end{table}

\subsection{Mobile Power Source Dispatch}
\label{ssec:mps}

\textbf{Parameters.} MPS $m\in\calM$ is characterized by active and apparent power limits $\overline P_m$ and $\overline S_m$, initial stored energy $e_{m,0}$, transit speed $v_m$, and a set of candidate connection buses $\calN_m$. 

\textbf{States.} The state of MPS $m$ includes mode (idle, moving, connected, or retired), road location on $\calG^{\rm tr}$ with remaining transit distance, connected bus and target load set, requested and realized power outputs, and remaining stored energy $e_{m,t}$, with $u^{\rm MPS}_{m,t}\in\{0,1\}$ being the electrical connection status.

\textbf{Actions.} Unit $m$ is controlled through action $a^{\rm MPS}_{m,t}\in\calA^{\rm MPS}_m(s_t)$, under which the unit is routed to a candidate connection bus in $\calN_m$, set with active and reactive power outputs $(p^{\rm MPS}_{m,t}, q^{\rm MPS}_{m,t})$, or disconnected with zero output (Table~\ref{tab:mps}). A connection action is admissible only at an unfaulted candidate bus in $\calN_m$ with a non-empty target load set within the same electrical island. Setpoints exceeding inverter rating $\overline S_m$ or stored energy $e_{m,t}$ are projected onto the capacity boundary. When an island is re-supplied by the main grid, connected MPSs are released. Idle/wait actions are always admissible.

\begin{table}[!t]
\caption{Operational Constraints of Mobile Power Source Dispatch}
\label{tab:mps}
\centering
\footnotesize
\setlength{\tabcolsep}{3.5pt}
\renewcommand{\arraystretch}{1.15}
\begin{tabularx}{\columnwidth}{@{}l>{\raggedright\arraybackslash}X@{}}
\toprule
\textbf{Aspect} & \textbf{Operational Formulation and Rules} \\
\midrule
Capacity Limits & Inverter output satisfies $0\le p^{\rm MPS}_{m,t}\le\overline P_m$, $q^{\rm MPS}_{m,t}\geq0$, and $(p^{\rm MPS}_{m,t})^{2}+(q^{\rm MPS}_{m,t})^{2}\le\overline S_m^{\,2}$; an over-rated setpoint is clipped in active power and scaled proportionally to the apparent-power circle. \\
Energy Dynamics & Stored energy evolves as $e_{m,t+1}=e_{m,t}-p^{\rm MPS}_{m,t}\tau^{\rm svc}_{m,t}\ge0$, with $\tau^{\rm svc}_{m,t}\le\tau^{\rm act}_{m,t}$; the unit is permanently retired upon depletion ($e_{m,t}=0$). \\
Location Coupling & Power injection requires physical arrival and co-location at the target bus node on $\calG^{\rm tr}$. \\
Interconnection & Connection requires an unfaulted bus in $\calN_m$ and an explicitly declared non-empty target load set; grid re-supply releases the MPS. \\
\bottomrule
\end{tabularx}
\end{table}

\subsection{Restoration Objectives and Evaluation Criteria}
\label{ssec:objective}

\textbf{Fault clearance.} All damaged network components must be fully repaired ($z_{d,T}\ge q_d$, $\forall d\in\calD$) by the end of the restoration horizon $T$.

\textbf{Primary objective.} Candidate restoration schedules are evaluated primarily by the cumulative priority-weighted active energy served over the planning horizon $\calT$. Let $D_w=\sum_{\ell\in\calL}w_\ell P_\ell>0$ denote the total priority-weighted active demand. The within-period weighted service ratio at period $t$ is defined as
\begin{equation}
\eta_t=\frac{1}{D_w}\sum_{\ell\in\calL}w_\ell P_\ell u_{\ell,t},
\label{eq:eta}
\end{equation}
and $\bar\eta_t$ is defined analogously using the end-of-period service ratio $\bar u_{\ell,t}$. With time-decay parameter $\zeta\in[0,1/(T-1))$ and period weights $\omega_t=1-\zeta t$, the cumulative service score of trajectory $\tau=(s_0,a_0,\ldots,a_{T-1},s_T)$ is
\begin{equation}
J_{\rm svc}(\tau)=
\frac{\sum_{t\in\calT}\omega_t\eta_t}
{\sum_{t\in\calT}\omega_t}. \label{eq:svc}
\end{equation}

\textbf{Secondary metrics.} The endpoint score is defined as
\begin{equation}
J_{\rm ep}(\tau)=\frac{1}{T}\sum_{t\in\calT}\bar\eta_t. \label{eq:endpointscore}
\end{equation}
In all evaluations, $\zeta$ is set to 0, reducing $J_{\rm svc}$ to the unweighted average service ratio across the $T=30$ decision periods (excluding the initial damaged state $s_0$). The final service ratio, the full-repair count, and the voltage violation rate are reported as complementary metrics in Section~\ref{sec:studies}. For the high-priority load subset $\calL^{\rm hi}\equiv\{\ell\in\calL\mid w_\ell\ge5.0\}$ with $\sum_{\ell\in\calL^{\rm hi}}w_\ell P_\ell>0$, the high-priority service score is
\begin{equation}
J_{\rm hi}=\frac{\sum_t\omega_t\eta_t^{\rm hi}}{\sum_t\omega_t}, \qquad \eta_t^{\rm hi}=\frac{\sum_{\ell\in\calL^{\rm hi}}w_\ell P_\ell u_{\ell,t}}{\sum_{\ell\in\calL^{\rm hi}}w_\ell P_\ell}. \label{eq:jhi}
\end{equation}


\section{The SwiftDSR Framework}
\label{sec:swiftdsr}

\begin{figure*}[!t]
\centering
\includegraphics{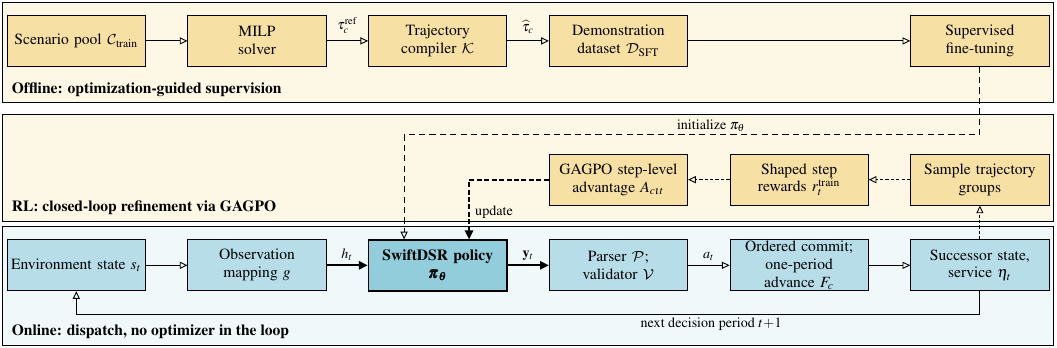}
\caption{SwiftDSR training and online dispatch architecture. SFT phase: long-horizon MILP-generated schedules are compiled via $\mathcal K$, aggregated into the demonstration dataset $\mathcal D_{\rm SFT}$, and used for SFT policy initialization. RL phase: at each decision period $t$, the observation prompt $h_t$ is constructed, structured text $\mathbf y_t$ is generated by policy $\pi_\theta$, the generated commands are processed by parser $\mathcal P$ and validator $\mathcal V$ into action $a_t$, and the system is advanced by simulator $F_c$ to successor state $s_{t+1}$. Policy $\pi_\theta$ is refined through closed-loop RL using step-level advantage estimates broadcast across response tokens.}
\vspace{-10pt}
\label{fig:swiftdsr}
\end{figure*}

Section~\ref{sec:problem} specifies the state $s_t$, the admissible action set $\calA(s_t)$, the transition $F_c$, and the service objective $J_{\rm svc}$, leaving open the dispatch policy that maps $s_t$ to $a_t$ to be determined. While online realization of this mapping via MILP is hindered by combinatorial growth and solver timeouts under operational deadlines, conventional DRL methods have limited expressive power, and their formulations are structurally tied to fixed-dimensional state and action spaces. In SwiftDSR, these limitations are addressed by shifting computationally intensive mathematical optimization offline for policy supervision, using the expressiveness and generalizability of LLMs through a structured command language for policy learning, and retaining only fast inference online for fast decision support. 
Policy training is structured into two sequential stages (Fig.~\ref{fig:swiftdsr}):
\begin{enumerate}
\item \textbf{SFT Initialization:} Offline MILP solutions are converted into sequential primitive demonstration trajectories. The policy parameters are initialized via SFT of the base LLM to reproduce valid command syntax and constraint-compliant multi-resource dispatch patterns demonstrated by the MILP solver, establishing a behavioral prior for subsequent refinement.
\item \textbf{Closed-Loop RL Refinement:} Because covariate shift and compounding errors can arise when a policy trained on static SFT demonstrations is rolled out, GAGPO~\cite{zhu2026gagpo} is applied to simulated restoration episodes to refine the policy via physical simulator feedback, enabling the agent to compensate for compounding rollout errors, explore alternative restoration actions, and optimize a shaped surrogate of the cumulative service objective ($J_{\rm svc}$).
\end{enumerate}


The two-stage learning strategy exploits the complementary strengths of mathematical optimization and reinforcement learning. Offline MILP solutions provide structured supervision for learning coordinated, long-horizon restoration strategies, avoiding the difficulty of discovering such strategies from scratch through RL. Subsequent closed-loop RL allows the policy to compensate for discrepancies between the simplified optimization model and the physical simulation environment, while exploring alternative restoration strategies beyond the potentially suboptimal MILP demonstrations. This enables the learned policy to potentially surpass its optimization-based teacher in restoration performance while retaining fast online inference.

\subsection{Optimization-Guided Demonstration Generation}
\label{ssec:method_sft_data}

Mathematical optimization is employed offline to generate demonstration trajectories for supervised policy initialization.

For each training scenario $c$, a reference schedule $\tau_c^{\rm ref}$ is obtained by the MILP solver. Continuous-time and multi-step solver decisions are mapped into sequential primitive action vectors by the deterministic trajectory compiler $\mathcal K$ as
\begin{equation}
\widehat\tau_c=\mathcal K(\tau_c^{\rm ref})
=(\widehat a_{c,0},\ldots,\widehat a_{c,T_c-1}).
\label{eq:compiler}
\end{equation}
Time indices, same-period resource commands, switch batches, and explicit wait actions are synchronized by the compiler. Each compiled action $\widehat a_{c,t}$ is serialized into a target assistant response string $\widehat{\mathbf y}_{c,t}$ via a deterministic serializer. Each prompt $h_{c,t}$ is rendered from the replay of $\widehat\tau_c$ in simulator $F_c$, and schedules that fail the command checks or leave DPs unrepaired are discarded; $T_c$ is the number of replayed periods.

Because identical observation-action pairs can recur across scenarios and restoration horizons can vary, the SFT dataset is structured as the multiset union
\begin{equation}
\mathcal D_{\rm SFT}=
\biguplus_{c\in\mathcal C_{\rm train}}
\biguplus_{t=0}^{T_c-1}
\{(h_{c,t},\widehat{\mathbf y}_{c,t})\}.
\label{eq:sftdata}
\end{equation}

\subsection{SFT: Optimization-Guided Policy Initialization}

At each decision period $t$, the observation prompt $h_t$ is constructed by an observation mapping $g(\cdot)$, which serializes the environment state $s_t$ defined in Section~\ref{sec:problem} and the recent execution history into structured text. Specifically, $h_t$ encodes the restoration objective, the period index $t$, the line damage status (repair progress $\mathbf z_t$ and completion indicators $\bm\chi_t=(\chi_{d,t})_{d\in\calD}$), the positions and capacities of field resources (RC positions, transit distances, and remaining repair-work budgets $b_{r,t}$ from $\mathbf x^{\rm RC}_t$; MPS positions, connection statuses $u^{\rm MPS}_{m,t}$, and remaining energy $e_{m,t}$ from $\mathbf x^{\rm MPS}_t$), the energized topology determined by switch statuses $\bm\sigma_t$ and cleared faults, and the previous-period load service fractions $\mathbf u_{t-1}$, followed by a sliding window of recent execution history. 
Model generations consist of an intermediate rationale followed by an action block with up to a given number of ordered primitive commands. While end-to-end response generation is tracked, only the action block is parsed and validated for physical execution. The command primitives are RC move and repair, MPS move and output setpoint, switch opening and closing, and a global wait, with resources and network elements referred to by their identifiers in $h_t$.

The execution follows a four-stage parse--validate--commit--advance procedure. Parser $\mathcal P$ checks whether the generated response conforms to the required action-block format and the canonical command grammar; if parsing fails, the entire response is replaced by a one-period wait action. Otherwise, the commands are partitioned by validator $\mathcal V$, in their generated order, into contiguous resource-specific groups, and each batched switching operation forms one group. Each group is validated and committed as an atomic unit: valid compound sequences (e.g., RC transit followed by repair, idle-MPS transit followed by power injection, connected-MPS zero output followed by transit, and batched switch reconfiguration) succeed together, whereas a group that violates a non-voltage admissibility condition in Section~\ref{sec:problem} is rolled back to its pre-group state without affecting previously accepted groups. Groups are committed in their generated order within the same decision period (ordered commit), so that each group is checked against the electrical and topological state left by the earlier committed groups. After all groups are processed, the system is advanced by simulator $F_c$ through one period ($\Delta t = 1$~h), in which fractional travel, repair progress, and power-flow-based service are applied across the feeder.


Let $\varpi$ index demonstration transitions in $\mathcal D_{\rm SFT}$ and $p$ index target-token positions. Let $y_{\varpi,p}$ be the $p$th token of the target response, $H_{\varpi,p}=(h_\varpi,y_{\varpi,<p})$ its causal context prefix, and $\xi_{\varpi,p}\in\{0,1\}$ the loss mask (active for rationale and action tokens, zero for prompt and padding tokens). The token-normalized SFT objective is formulated as
\begin{equation}
\mathcal L_{\rm SFT}(\theta)=
-\frac{\sum_\varpi\sum_p \xi_{\varpi,p}
\log\pi_\theta(y_{\varpi,p}\mid H_{\varpi,p})}
{\sum_\varpi\sum_p \xi_{\varpi,p}}.
\label{eq:sftloss}
\end{equation}

\subsection{RL: Closed-Loop Policy Refinement via GAGPO}

To further optimize sequential decision-making over closed-loop restoration trajectories, GAGPO~\cite{zhu2026gagpo} is adopted in SwiftDSR. GAGPO is a critic-free, step-aligned RL algorithm in which a parameterized value network is replaced by an empirical group-return baseline and multi-step temporal-difference (TD) advantage credit is propagated through generalized advantage estimation (GAE)~\cite{schulman2016gae,schulman2017ppo}.

Training is driven by a shaped step reward that is used exclusively during policy learning:
\begin{equation}
r_t^{\rm train}=r_t^{\rm service}+r_t^{\rm repair}+r_t^{\rm terminal}-c_t^{\rm invalid}-c_t^{\rm time}-c_t^{\rm other}. \label{eq:reward}
\end{equation}
Within-period service and repair progress are rewarded by their corresponding component terms, with a terminal completion bonus also included, while invalid actions, elapsed time, and other auxiliary terms are penalized. During RL training, voltage constraints are treated as soft constraints through reward penalties included in $c_t^{\rm other}$, rather than by rejecting voltage-infeasible actions.

Let $c$ index a training scenario in $\mathcal C_{\rm train}$ and its associated rollout group, $\iota$ a rollout trajectory of $T_{c\iota}$ periods within group $c$, $t$ index a decision period, and $p$ index a response-token position. For the shaped step reward $r^{\rm train}_{c\iota t}$ in \eqref{eq:reward}, the discounted return-to-go with discount factor $\gamma_G$ is $R_{c\iota t}=\sum_{u=t}^{T_{c\iota}-1}\gamma_G^{\,u-t}r^{\rm train}_{c\iota u}$. Let $h_{c\iota t}$ denote the serialized observation prompt. The set of transitions sharing the same prompt $h_{c\iota t}$ and the full pool of transitions for group $c$ are $\mathcal G_{c\iota t}\equiv\{(\jmath,u):h_{c\jmath u}=h_{c\iota t}\}$ and $\mathcal I_c=\{(\iota,t):0\leq t<T_{c\iota}\}$. The grouped value baseline is defined as:
\begin{equation}
\bar V_c(h_{c\iota t})=
\begin{cases}
|\mathcal G_{c\iota t}|^{-1}
\displaystyle\sum_{(\jmath,u)\in\mathcal G_{c\iota t}}R_{c\jmath u},
&|\mathcal G_{c\iota t}|\geq G_{\min},\\[2mm]
|\mathcal I_c|^{-1}
\displaystyle\sum_{(\jmath,u)\in\mathcal I_c}R_{c\jmath u},
&|\mathcal G_{c\iota t}|<G_{\min},
\end{cases}
\label{eq:gagpovalue}
\end{equation}
where $G_{\min}$ is a minimum sample size threshold.

With terminal condition $\bar V_c(h_{c\iota,T_{c\iota}})=0$, the TD residual and backward GAE recurrence with decay rate $\lambda_G$ are defined:
\begin{align}
\delta_{c\iota t}&=r^{\rm train}_{c\iota t}
+\gamma_G\bar V_c(h_{c\iota,t+1})-\bar V_c(h_{c\iota t}),      \label{eq:gagpotd}\\
\widetilde A_{c\iota t}&=\delta_{c\iota t}
+\gamma_G\lambda_G\widetilde A_{c\iota,t+1},\qquad
\widetilde A_{c\iota,T_{c\iota}}=0.                            \label{eq:gagpogae}
\end{align}
The sample mean $\mu_c$ and standard deviation $\varsigma_c$ over $\mathcal I_c$ are used to define the normalized step advantage:
\begin{equation}
A_{c\iota t}=\begin{cases}
0,&|\mathcal I_c|<2\ \text{or}\ \varsigma_c<\varsigma_{\rm floor},\\
(\widetilde A_{c\iota t}-\mu_c)/(\varsigma_c+\varepsilon_{\rm num}),
&\text{otherwise}.
\end{cases}
\label{eq:gagponorm}
\end{equation}
For the response-token mask $\xi_{c\iota tp}$, this scalar advantage is broadcast to the token level as $A_{c\iota tp}=\xi_{c\iota tp}A_{c\iota t}$.

The grouped temporal advantage estimator is adapted from GAGPO. The policy loss below is defined with token-level ratios, dual clipping, and fixed-length normalization.

The token-level probability ratio between current policy $\pi_\theta$ and the sampling policy $\pi_{\rm old}$ is defined through $\log\varrho_{c\iota tp}(\theta)=\log\pi_\theta(y_{c\iota tp}\mid H_{c\iota tp})-\log\pi_{\rm old}(y_{c\iota tp}\mid H_{c\iota tp})$. With asymmetric clipping bounds $\epsilon_-$ and $\epsilon_+$, let \(\operatorname{clip}(x,a,b)=\min\{\max\{x,a\},b\}\) and define:
\begin{align}
S_{c\iota tp}&=\min\!\left\{\varrho_{c\iota tp}A_{c\iota tp},\, \operatorname{clip}(\varrho_{c\iota tp},1-\epsilon_-,1+\epsilon_+) A_{c\iota tp}\right\}, \label{eq:gagpoclip}\\
S^{\rm dual}_{c\iota tp}&=
\begin{cases}
S_{c\iota tp},&A_{c\iota tp}\geq0,\\
\max\{S_{c\iota tp},c_{\rm dual}A_{c\iota tp}\},&A_{c\iota tp}<0.
\end{cases} \label{eq:dualclip}
\end{align}
To stabilize policy updates and regularize the policy toward the reference SFT policy $\pi_{\rm ref}$, a sample-wise KL surrogate is computed via $\Delta^{\rm KL}_{c\iota tp}=\log\pi_{\rm ref}(y_{c\iota tp}\mid H_{c\iota tp})-\log\pi_\theta(y_{c\iota tp}\mid H_{c\iota tp})$ and $\widehat K_{c\iota tp}=\operatorname{clip}(e^{\Delta^{\rm KL}_{c\iota tp}}-\Delta^{\rm KL}_{c\iota tp}-1,-10,10)$.

Let $\mathcal B$ denote an optimization minibatch containing $N_{\mathcal B}>0$ response sequences with at least one active token each, and let $P_{\max}$ denote the padded response width. For fixed-length normalization, token-level quantities are reduced as
\begin{equation}
\left\langle X\right\rangle_{\xi}=
\frac{\sum_{(c,\iota,t)\in\mathcal B}\sum_{p=1}^{P_{\max}}\xi_{c\iota tp}X_{c\iota tp}}
{N_{\mathcal B}P_{\max}},
\label{eq:rlreduction}
\end{equation}
where padding tokens are masked from the numerator ($\xi_{c\iota tp}\in\{0,1\}$) and fully masked auxiliary rows are excluded from $N_{\mathcal B}$. The fixed denominator $N_{\mathcal B}P_{\max}$ is determined by the response batch size and the padded sequence length rather than by the number of realized active tokens, so that the per-token weight remains constant across updates with different rationale and action lengths. The same reduction is applied to the dual-clipped surrogate with constant $c_{\rm dual}>1$, the KL penalty with coefficient $\beta$, and the entropy bonus with coefficient $\alpha_{\rm ent}$. With the policy entropy $\mathcal H(\pi_\theta)$, the RL loss is defined as:
\begin{equation}
\begin{aligned}
\mathcal L_{\rm RL}(\theta)={}&
-\left\langle S^{\rm dual}_{c\iota tp}\right\rangle_{\xi}
+\beta\left\langle\widehat K_{c\iota tp}\right\rangle_{\xi}\\
&-\alpha_{\rm ent}\left\langle\mathcal H(\pi_\theta)_{c\iota tp}\right\rangle_{\xi}.
\end{aligned}
\label{eq:rlloss}
\end{equation}

Rollout groups with zero reward variance across sampled trajectories are filtered out. During policy evaluation, objective scores \eqref{eq:svc} or \eqref{eq:jhi} are recomputed directly from realized physical trajectories; shaped rewards are used only during training.

\vspace{-10pt}

\subsection{Online Inference for Restoration Decision Support}

During online dispatch at decision period $t$, the observation prompt $h_t$ is formatted from the state fields and recent execution history described above, the structured response $\mathbf y_t$ is generated by policy $\pi_\theta$, candidate actions are parsed and validated by $\mathcal P$ and $\mathcal V$, respectively, with non-voltage admissibility conditions enforced, and the accepted commands are applied to the distribution system in program order. 

Since $h_t$ is structured text, operator inputs, such as updated damage status or crew availability, can be added to the prompt without reformulating an optimization model or reencodding a mathematical RL state space, rendering high adaptability of the proposed framework to time-critical decision support as system conditions evolve.


\section{Numerical Studies}
\label{sec:studies}

\subsection{Training and Evaluation Setup and Datasets}
\label{ssec:setup}

\begin{figure}[t]
\centering
\includegraphics{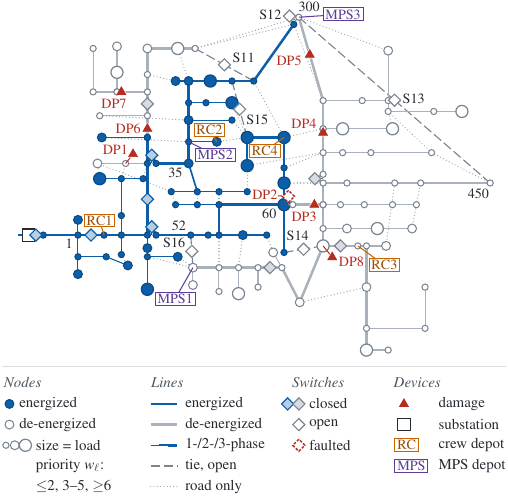}
\vspace{-4pt}
\caption{Initial condition of a representative restoration scenario in the
IEEE 123-node test system: recorded faults, switch states, RC and MPS
depots, and transportation links. Circle sizes of nodes denote
load priority weight; filled and open node markers denote energized and
de-energized states.}
\label{fig:case112}
\vspace{-16pt}
\end{figure}

\textbf{Test systems.}
The SwiftDSR framework is evaluated on the IEEE 13-node, 33-node, and 123-node
distribution test feeders over a horizon of $T=30$ restoration periods.
Feeder parameters and resource configurations are summarized in Table~\ref{tab:systems}.
The initial network state and physical resource configuration for a representative post-disaster scenario on the IEEE 123-node feeder (Case 112) are illustrated in Fig.~\ref{fig:case112}.

\begin{table}[t]
\caption{Test System and Scenario Configuration}
\label{tab:systems}
\centering\scriptsize
\setlength{\tabcolsep}{3.2pt}
\begin{tabular}{@{}lcccccc@{}}
\toprule
System & Buses & Total Switches & Tie Lines & Loads & RC/MPS & DP Range \\
\midrule
IEEE 13-node  & 13  &  2 & 1 &  9 & 2 / 2 & 2--5 \\
IEEE 33-node  & 33  & 10 & 5 & 32 & 2 / 2 & 5--8 \\
IEEE 123-node & 123 & 16 & 6 & 85 & 4 / 3 & 5--8 \\
\bottomrule
\end{tabular}
\vspace{-16pt}
\end{table}

\textbf{Training datasets.}
SFT is conducted using offline MILP demonstrations
compiled into sequential dispatch commands,
as detailed in Section~\ref{sec:swiftdsr}. The training corpus comprises
100 scenarios (1{,}580 transitions) on the IEEE 13-node system, 200 scenarios
(6{,}482 transitions) on the IEEE 33-node system, and 1{,}290 scenarios
(35{,}479 transitions) on the IEEE 123-node system, with 1{,}063 transitions
reserved for validation. For subsequent RL training, policy interaction
is conducted directly with the simulator on the training scenarios without
teacher schedules.

\textbf{Training configuration.}
SFT is performed with LoRA (rank 32, scaling factor 64, zero dropout), a learning rate of $2\times10^{-5}$ with cosine decay and 10\% warmup, and bfloat16 arithmetic. 
For RL, hyperparameters are set to $(\gamma_G,\lambda_G,G_{\min})=(0.95,0.8,4)$, $\varepsilon_{\rm num}=10^{-6}$, $\varsigma_{\rm floor}=0.01$, $(\epsilon_-,\epsilon_+)=(0.20,0.28)$, $c_{\rm dual}=3$, $\beta=0.01$, and $\alpha_{\rm ent}=0.002$.
The Qwen3.5-9B base model is fine-tuned for two epochs across four NVIDIA H200
GPUs using AdamW and a batch size of 32 per device. Maximum sequence lengths
are set to 4{,}864, 8{,}192, and 9{,}472 tokens for the IEEE 13-node, 33-node,
and 123-node systems, respectively. For RL, a learning rate of $3\times10^{-6}$,
a group size of 8, and a response length limit of 2{,}048 tokens are used. RL training is conducted for 100 episodes.

\begin{figure*}[t]
\centering
\includegraphics{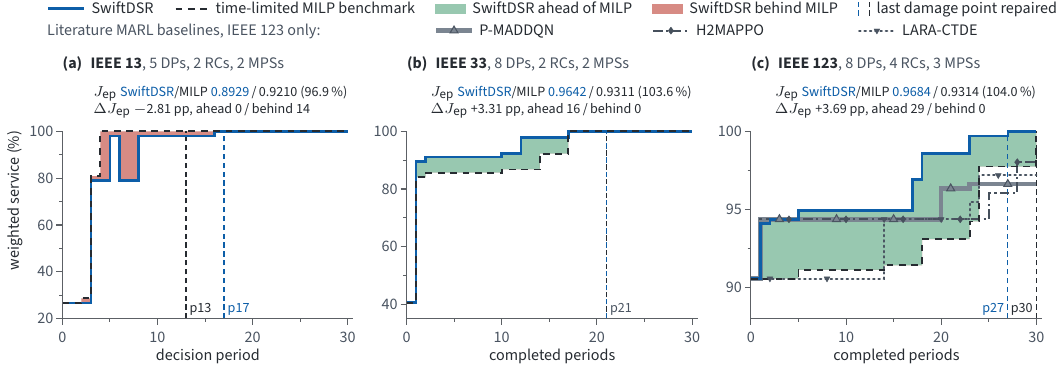}
\vspace{-6pt}
\caption{End-of-period weighted service $\bar\eta_t$ in illustrative IEEE 13-node, 33-node, and 123-node
restoration scenarios; vertical scales differ between panels. Annotations give $J_{\rm ep}$ and the numbers of periods in which SwiftDSR is ahead and behind.
The MILP references are obtained with the 1-h cap in (a) and (b) and the 12-h cap in (c); those in (b) and (c) are time-limited incumbents.
In (c), SwiftDSR and the literature MARL baselines are shown without post-decision voltage enforcement.}
\label{fig:three_feeder_trajectories}
\vspace{-10pt}
\end{figure*}

\textbf{Baseline methods.}
Two baseline categories are evaluated for comparison:

(i)~\emph{Time-limited MILP:} The full multi-period restoration problem ($T=30$) is formulated and solved as a monolithic MILP using Gurobi. MILP solves are highly time consuming and the restoration task is time-sensitive. Solver wall-clock time limits are therefore set to 1~h on the IEEE 13-node and 33-node systems and to 5~h and 12~h on the IEEE 123-node system, and a 3-h limit is additionally examined on all three systems (Table~\ref{tab:caps}). If the optimality tolerance (0.5\% relative gap) is not satisfied within the allotted time, the best integer incumbent found before timeout is evaluated through dynamic physical simulation. Related MILP formulations for sequential restoration~\cite{chen2018sequential}, coordinated repair and switching~\cite{arif2018outage,arif2022switching}, and joint RC and MPS dispatch~\cite{lei2019resilient,ding2020multiperiod} are reviewed in Section~\ref{sec:intro}.

(ii)~\emph{Adapted literature multi-agent RL:} Three representative MARL baselines, namely P-MADDQN~\cite{wang2022maddqn}, H2MAPPO~\cite{wang2024microgrid}, and the RL ablation of LARA~\cite{warrier2026lara} with centralized training and decentralized execution (LARA-CTDE), are trained for $2\times10^{6}$ environment steps (restoration periods) on a matched pool of 3{,}975 scenarios under the SwiftDSR task reward augmented with a dense repair term. In P-MADDQN and H2MAPPO, RCs and MPSs are dispatched by the learned agents, while network reconfiguration is executed by a deterministic microgrid central controller (MGCC) switching layer; in LARA-CTDE, switching actions are selected directly by the learned policy. The best validation checkpoint of each baseline is evaluated deterministically on the full 25-case IEEE 123-node test set with the same command parser and physical simulator as SwiftDSR. Two voltage-constraint variants are compared: a soft-constrained variant without hard voltage rejection and a hard-constrained variant with the post-decision voltage enforcement described below.

\emph{Post-decision voltage enforcement:} Each MARL baseline is also tested with a voltage-screening wrapper using the same checkpoint without retraining. Each proposed transition is checked against $[0.95,1.05]$~p.u. by three-phase forward/backward-sweep power flow. If a proposal fails, its commands are checked one by one and retained only when the resulting transition passes; if no command is accepted, a wait action is executed. Under the 1.045-p.u. substation voltage, all 25 test cases are voltage-feasible in their initial states, and every screened episode covers the full 30-period horizon. SwiftDSR is also evaluated with hard voltage rejection, reported as SwiftDSR (enforced).

\textbf{Evaluation scenarios.}
Evaluations are conducted on 25 physically matched restoration cases per system, and a separate 12-case IEEE 33-node subset is used for the training-stage study in Section~\ref{ssec:rlstudy}. On the IEEE 123-node system, the 25-case test set is drawn from a 600-scenario damage pool, with 5--8 DPs per scenario and a total repair demand between 50 and 80 repair-work units. Candidate scenarios are verified against the SFT corpus, the RL training roster, and the validation roster by fault signature, and any scenario physically matching a supervised or validation case is excluded; the retained candidates are then sampled across the DP and makespan strata, ensuring that the scenario set is not aligned with any single method. For all methods on this system, the substation voltage setpoint is fixed at 1.045~p.u., which lies within ANSI C84.1 Range~A, to compensate for the cumulative voltage drop along the long 4.16-kV radial branches, and each MPS-formed island is referenced to 1.00~p.u. The RL-refined SwiftDSR policy is evaluated with deterministic greedy decoding and a single rollout per test case ($K=1$).

\textbf{Evaluation metrics.}
The fixed-horizon weighted-service score $J_{\rm svc}$ in \eqref{eq:svc} ($\zeta=0$), averaged over the 25 test cases, is used as the primary restoration quality metric for all methods. Two additional restoration metrics are reported: the final restored service ratio $\bar\eta_{T-1}$ and the full-repair count $k/25$, i.e., the number of scenarios (among the total of 25) in which every DP is completely repaired ($\chi_{d,T}=1$, $\forall d\in\calD$).

\begin{table}[b]
\caption{Restoration Performance on the IEEE 13- and 33-Node Systems
(25-Case Test Set)}
\label{tab:quality1333}
\centering\scriptsize
\setlength{\tabcolsep}{4pt}
\begin{tabular}{@{}llcccc@{}}
\toprule
Feeder & Method & \makecell{Mean\\$J_{\rm svc}$} & \makecell{Final\\svc.} & \makecell{Full rep.\\$k/25$} & \makecell{Runtime\\(s)} \\
\midrule
13-node & SwiftDSR                    & 0.926 & 1.000 & 25/25 &  28.0 \\
        & MILP (1-h cap)              & 0.960 & 1.000 & 25/25 &  22.0 \\
\midrule
33-node & SwiftDSR                    & 0.834 & 0.984 & 24/25 &   119.9 \\
        & MILP (1-h cap)              & 0.786 & 0.847 & 19/25 & 3{,}628 \\
        & MILP (3-h cap)              & 0.919 & 0.965 & 22/25 & 10{,}829 \\
\bottomrule
\end{tabular}
\end{table}

On the 123-node system, the \emph{VVR} is also reported as the percentage of physical bus-periods with voltage violations. For scenario $c$ with bus set $\calN_c$, $\ind_{c,t,i}^{\rm viol}=1$ if bus $i$ is energized and either any of its phase voltages at the end of period $t$ lies outside $[0.95,1.05]$~p.u. or no converged power-flow solution is obtained for its island; otherwise, $\ind_{c,t,i}^{\rm viol}=0$. Each bus is counted at most once per period, even if multiple phases violate the bounds. Over the evaluated scenario set $\calC$,
\begin{equation}
\mathrm{VVR} = \frac{\sum_{c\in\calC}\sum_{t=0}^{T-1} \sum_{i\in\calN_c} \ind_{c,t,i}^{\rm viol}}{\sum_{c\in\calC} T |\calN_c|} \times 100\%.
\label{eq:vvr}
\end{equation}
All physical buses enter the denominator, and de-energized buses contribute no violations. Trajectories that end before $T$ are extended to $T$ by holding the last committed state.

The computational efficiency of SwiftDSR is evaluated using 
the per-period decision-loop latency $L_{{\rm swift},t}$, 
which includes prompt rendering, tokenization, model 
generation, command parsing and validation, and simulator 
advancement. The total latency over a restoration episode 
is calculated as 
$L_{\rm ep}^{\rm swift}=\sum_{t\in\mathcal{T}}L_{{\rm swift},t}$. 
Model generation latency $L_{\rm gen}$ is also reported 
separately to characterize the computational cost of LLM 
inference.

Final service ratios are reported as means in Tables~\ref{tab:quality1333} and~\ref{tab:quality123}; runtimes and MILP optimality gaps are reported as medians. For learned policies, runtime is the total inference time over the 30-period episode, except for SwiftDSR on the 33-node system, for which the full-episode latency $L_{\rm ep}^{\rm swift}$, additionally including prompt rendering, parsing, validation, and simulator advancement, is reported. The total solver wall-clock time is reported as the MILP runtime.

\vspace{-8pt}

\subsection{Restoration Performance}
\label{ssec:quality}

The restoration performance of SwiftDSR, the time-limited MILP benchmark,
and literature DRL baselines is summarized in Tables~\ref{tab:quality1333}
and~\ref{tab:quality123}.

\begin{table}[t]
\caption{Restoration Performance on the IEEE 123-Node System
(25-Case Test Set)}
\label{tab:quality123}
\centering\scriptsize
\setlength{\tabcolsep}{4pt}
\begin{tabular}{@{}lccccc@{}}
\toprule
Method & \makecell{Mean\\$J_{\rm svc}$} & \makecell{Final\\svc.} & \makecell{Full rep.\\$k/25$} & \makecell{VVR\\(\%)} & \makecell{Runtime\\(s)} \\
\midrule
SwiftDSR                       & 0.775           & 0.996 & 21/25 &  0.5 &    292.2 \\
SwiftDSR (enforced)            & 0.772           & 0.998 & 21/25 &  0.0 &    339.7 \\
MILP (5-h cap)                 & 0.200           & 0.240 &  4/25 &  0.0 & 18{,}095 \\
MILP (12-h cap)                & 0.341           & 0.427 &  8/25 &  0.0 & 43{,}294 \\
\midrule
\multicolumn{6}{@{}l}{\emph{Literature MARL, no voltage enforcement}} \\
P-MADDQN                       & 0.745           & 0.831 &  0/25 & 18.7 &     20.6 \\
H2MAPPO                        & 0.753           & 0.824 &  2/25 & 10.9 &     19.0 \\
LARA-CTDE                      & 0.746           & 0.854 &  1/25 &  3.6 &     22.1 \\
\midrule
\multicolumn{6}{@{}l}{\emph{Literature MARL, post-decision voltage enforcement}} \\
P-MADDQN                       & 0.581           & 0.674 &  0/25 &  0.0 &     56.5 \\
H2MAPPO                        & 0.611           & 0.683 &  1/25 &  0.0 &     46.4 \\
LARA-CTDE                      & 0.678           & 0.765 &  0/25 &  0.0 &     67.9 \\
\bottomrule
\end{tabular}
\par\vspace{1pt}
{\raggedright MILP cases without a repair-progressing incumbent at the time limit (19/25 at 5~h and 14/25 at 12~h) are assigned zero service; over the remaining cases, the mean $J_{\text{svc}}$ is 0.834 (5~h) and 0.776 (12~h).\par}
\vspace{-12pt}
\end{table}

\begin{table}[t]
\caption{Impact of Wall Time Caps on MILP Solutions on the Three Feeders}
\label{tab:caps}
\centering\scriptsize
\setlength{\tabcolsep}{4pt}
\begin{tabular}{@{}llcccc@{}}
\toprule
Feeder & Method & \makecell{Mean\\$J_{\text{svc}}$} & \makecell{Runtime\\(s)} & \makecell{Gap\\(\%)} & \makecell{Full rep.\\$k/25$} \\
\midrule
13-node  & MILP (1-h cap)    & 0.960           &     22.0 & $\le$0.5   & 25/25 \\
          & MILP (3-h cap)    & 0.960           &     22.0 & $\le$0.5   & 25/25 \\
          & SwiftDSR          & 0.926           &    28.0 &   --       & 25/25 \\
\midrule
33-node  & MILP (1-h cap)    & 0.786           & 3{,}628 & 12.6 & 19/25 \\
          & MILP (3-h cap)    & 0.919           & 10{,}829 & 2.5 & 22/25 \\
          & SwiftDSR          & 0.834           &    119.9 &   --       & 24/25 \\
\midrule
123-node & MILP (3-h cap)    & 0.065           & 10{,}901 & 115.5&  0/25 \\
          & MILP (5-h cap)    & 0.200           & 18{,}095 & 119.6&  4/25 \\
          & MILP (12-h cap)   & 0.341           & 43{,}294 &  42.5&  8/25 \\
          & SwiftDSR          & 0.775           &    292.2 &   --       & 21/25 \\
\bottomrule
\end{tabular}
\par\vspace{1pt}
{\raggedright Numbers of instances solved within the 0.5\% gap, stopped at the time limit, and certified infeasible are 25/0/0 on the 13-node system under both limits, 3/22/0 (1~h) and 7/18/0 (3~h) on the 33-node system, and 0/25/0 on the 123-node system under all limits.\par}
\vspace{-12pt}
\end{table}

On the small-scale IEEE 13-node system, all MILP instances are solved within the 0.5\% gap in at most 88~s, and a higher mean $J_{\rm svc}$ of 0.960 is obtained than the 0.926 of SwiftDSR. All repairs are completed in 25/25 cases by both methods. Since the MILP is solved well within the 1-h decision period on this small system, the advantage of SwiftDSR is expected mainly on larger systems.

On the IEEE 33-node system, a mean $J_{\rm svc}$ of 0.834 is attained by SwiftDSR, with full repair in 24/25 cases. A lower mean service is obtained by the 1-h MILP (0.786) and a higher one by the 3-h MILP (0.919), but all repairs are completed in only 19/25 and 22/25 cases.

On the IEEE 123-node system, a mean $J_{\rm svc}$ of 0.775 is attained by SwiftDSR, which is slightly higher than those of the MARL baselines without voltage enforcement (0.745--0.753) and significantly higher than those with enforcement (0.581--0.678) and of the 5-h and 12-h MILP (0.200 and 0.341). All repairs are completed in 21/25 cases. The VVR of SwiftDSR is 0.5\%, significantly lower than those of the MARL baselines without voltage enforcement (3.6\%--18.7\%), while the 5-h and 12-h MILP benchmarks maintain 0.0\% VVR. These results are obtained with a total inference time of 292.2~s per case, whereas the MILP incumbents are obtained after 5 and 12~h of solver time. With voltage enforcement, SwiftDSR has a VVR of 0.0\% and a mean $J_{\rm svc}$ of 0.772, demonstrating full compliance with the grid physical constraints. Mean final service rises to 0.998, and runtime increases to 339.7~s per case, still far lower than the time-limited MILPs.

Within the 5-h and 12-h limits, repair-progressing MILP incumbents are found in only 6/25 and 11/25 cases; consequently, all repairs are completed in only 4/25 and 8/25 cases. For the MARL baselines, full repair is achieved in at most 2/25 cases, and the mean final service of 0.824--0.854 remains below the 0.996 of SwiftDSR. With post-decision voltage enforcement, their VVR is 0.0\%, matching SwiftDSR (enforced), but mean $J_{\rm svc}$ decreases to 0.581--0.678, and full repair is achieved in at most 1/25 cases.

The dynamic 30-period restoration trajectories across the three test feeders are illustrated in Fig.~\ref{fig:three_feeder_trajectories}. The plotted end-of-period service $\bar\eta_t$ and the endpoint score $J_{\rm ep}$ differ from $J_{\rm svc}$, which is computed from within-period service.

\subsection{Impact of Time Caps on MILP Solutions}
\label{ssec:caps}

Gurobi performance over 25 deterministic test cases per feeder (0.5\% gap tolerance, two threads) under different runtime limits is summarized in Table~\ref{tab:caps}. 
If the prescribed optimality gap is not achieved within the allotted time, the best feasible solution found by the MILP solver is retained. The resulting restoration schedule is then replayed in the same physical simulator used to evaluate SwiftDSR, ensuring consistent evaluation across methods.
When the runtime limit is increased from 1 to 3~h, identical solutions are obtained on the IEEE 13-node feeder, since all instances terminate within 1~h. On the 33-node feeder, the number of instances solved within the 0.5\% gap increases from 3 to 7, the median gap is reduced from 12.6\% to 2.5\%, and the mean service rises from 0.786 to 0.919. On the 123-node feeder, the gap tolerance is not reached in any case, and repair-progressing incumbents are found in only 8, 6, and 11 of 25 cases at 3, 5, and 12~h, which yields mean service scores of 0.065, 0.200, and 0.341 and full repair in at most 8/25 cases. Although mean service increases with the time limit, it remains below the 0.775 of SwiftDSR, and each of the three limits exceeds the 1-h decision period. Overall, these results demonstrate that SwiftDSR can achieve high-quality restoration strategies while reducing computational time by orders of magnitude compared with conventional MILP-based approaches on larger distribution systems.

\subsection{Policy Progression from SFT to RL}
\label{ssec:rlstudy}

Policy performance across training stages on the IEEE 33-node system is reported in Table~\ref{tab:sft_rl} for the 12-case development set, which is evaluated under deterministic decoding and kept separate from the 25-case test sets in Tables~\ref{tab:quality1333}--\ref{tab:caps}.

\begin{table}[t]
\caption{Policy Progression from SFT to RL on the IEEE 33-Node System
(12-Scenario Development Set)}
\label{tab:sft_rl}
\centering\scriptsize
\setlength{\tabcolsep}{4pt}
\begin{tabular}{@{}lcccc@{}}
\toprule
Policy stage & Update & \makecell{Full repair\\rate} & $J_{\rm svc}$ & \makecell{Final\\service} \\
\midrule
Zero-shot base model & -- & 0.000 & --    & 0.000 \\
SFT initialization   & 0  & 0.667 & 0.362 & 0.742 \\
RL refinement        & 40 & 0.750 & 0.426 & 0.667 \\
\bottomrule
\end{tabular}
\vspace{-12pt}
\end{table}

Without domain fine-tuning, unconstrained text is generated by the zero-shot base model but fails to pass syntax parsing, causing idle/wait actions to be applied by default. Through SFT, valid command syntax and baseline dispatch behavior are established. 
Policy decisions are further refined through RL on closed-loop environmental transitions. After 40 RL updates, cumulative service $J_{\rm svc}$ is increased from 0.362 to 0.426 and the full-repair rate from 0.667 to 0.750, while the final-step service ratio decreases modestly from 0.742 to 0.667.These results demonstrate the effectiveness of the two-stage training strategy, with SFT establishing restoration capabilities and RL further improving the learned policy beyond the suboptimal strategies demonstrated by time-limited MILP. 

\textbf{Method scope.} A unified command interface for crew routing, mobile generation, network switching, and wait actions is used across all three distribution systems. Physical topology and operational constraints are conveyed to the policy through structured observation tokens. The numerical results demonstrate that this common schema can be applied effectively across 13-, 33-, and 123-node systems. Zero-shot transfer to unseen feeder layouts and direct runtime comparisons with online warm-started solvers on identical hardware represent directions for further investigation.

\section{Conclusion}
\label{sec:conclusion}


This paper presented SwiftDSR, an optimization-guided LLM policy learning framework for coordinated RC, MPS, and switching dispatch in DSR. The two-stage training strategy enables the policy to inherit and further improve restoration strategies demonstrated by MILP. Numerical studies demonstrate that SwiftDSR achieves high-quality restoration strategies with substantial computational advantages over MILP, particularly as problem complexity increases. Compared with conventional MARL, SwiftDSR exhibits superior restoration capabilities and better compliance with electrical operating constraints. The unified language-based representation further enables a single learned policy to accommodate different network topologies and resource configurations. Future work will investigate generalization to unseen networks and restoration decision-making under uncertain and evolving field conditions.

\end{document}